# Metal-Semiconductor-Metal DUV Photodetectors Based on MOCVD-Grown Rutile $GeO_2$ (111) Films

Imteaz Rahaman[1,*], Botong Li[1,*], Seyedeh Shadi Mirmohammadi[1,*], Afrouz Taherian[1,*], Berardi Sensale Rodriguez[1,2], Michael A. Scarpulla[1,3], Steve Blair[1,a], and Kai Fu[1,a]

[1]Department of Electrical and Computer Engineering, The University of Utah, Salt Lake City, UT 84112, USA

[2]Universitat Politecnica de Catalunya, Barcelona 08034, Spain

[3]Department of Materials Science and Engineering, The University of Utah, Salt Lake City, UT 84112, USA

[*] Authors contributed equally

[a] Corresponding authors' e-mail: blair@ece.utah.edu; kai.fu@utah.edu

## Abstract

Rutile $GeO_2$ (r-$GeO_2$) is an emerging ultrawide-bandgap (UWBG) oxide semiconductor with strong potential for deep-ultraviolet (DUV) photodetection. In this paper, a lateral metal-semiconductor-metal (MSM) photodetector is demonstrated based on undoped r-$GeO_2$ (111) epitaxially grown on r-$TiO_2$ (111) by metal-organic chemical vapor deposition (MOCVD) using seed-driven stepwise crystallization (SDSC). The detector has an active area of 250 µm × 300 µm, an interdigitated electrode spacing of 20 µm, and exhibits an ultralow dark current in the $\sim 10^{-12}$ A range. Under DUV illumination at wavelengths of 233–267 nm, the photocurrent and responsivity increase with applied bias, consistent with enhanced carrier separation and collection. A maximum responsivity of 2.1 mA/W is obtained at +10 V under 233 nm illumination, corresponding to an external quantum efficiency of approximately 1.1% and a specific detectivity of $\sim 3.7 \times 10^{10}$ Jones. At a fixed bias of +10 V, the photocurrent rises and falls reproducibly as the illumination is switched on and off, while the slow decay after light-off suggests trap-assisted carrier relaxation.

KEYWORDS: rutile, $GeO_2$, MOCVD, UV, MSM photodetector, responsivity

Solar-blind deep-ultraviolet (DUV) photodetectors operate in the 200–280 nm spectral window, where terrestrial solar radiation is strongly absorbed by the ozone layer, enabling low-background detection of artificial UV sources. This spectral selectivity is attractive for flame monitoring, high-voltage discharge detection, space communication, and defense-related sensing, where a high signal-to-noise ratio and low false-alarm operation are critical.[1–10] High-performance solar-blind detectors require ultrawide-bandgap (UWBG) semiconductors with strong DUV absorption, low intrinsic carrier concentration, high breakdown field, and thermal/environmental stability. [11–14] UWBG semiconductor materials, such as AlGaN, $\beta$-$Ga_2O_3$, AlN, and diamond, are promising for DUV detectors.[15–26] Rutile $GeO_2$ (r-$GeO_2$) has recently emerged as a promising oxide UWBG semiconductor for power electronics and DUV optoelectronics due to its promising properties. r-$GeO_2$ offers a wide bandgap of 4.4–5.1 eV, a predicted breakdown field of ~7 MV $cm^{-1}$, relative dielectric constant of ~12.2, electron mobility up to 377 $cm^2$ $V^{-1}$ $s^{-1}$, thermal conductivity of ~52.9 W $m^{-1}$ $K^{-1}$, and a Baliga figure of merit (BFOM) of ~139.7 GW $cm^{-2}$, slightly exceeding that of $\beta$-$Ga_2O_3$. [27–34] Its rutile structure is also predicted to support ambipolar doping, with hole mobilities of ~27–29 $cm^2$ $V^{-1}$ $s^{-1}$, making r-$GeO_2$ attractive for future bipolar oxide devices. [32,34,35]

Recent $GeO_2$-based photodetectors have demonstrated promising UV sensitivity while also exposing critical challenges associated with defects, trapping, and phase stability. Zang *et al.* reported top-gated three-terminal $GeO_2$/$SiO_2$ heterojunction solar-blind photodetectors at 213 nm, achieving a photo-to-dark current ratio (PDCR) of 63.84, a responsivity of $2.36 \times 10^{-7}$ A/W, rise/decay times of 0.11/0.15 s, and a detectivity of $3.67 \times 10^5$ Jones.[36] Li *et al.* showed that a $SiO_2$ interlayer in a self-powered $GeO_2$/$SiO_2$/$\beta$-$Ga_2O_3$ heterojunction photodetector (213 nm) reduced the dark current 129-fold and increased the photo-to-dark current ratio (PDCR) 3.3-fold[37]. Liu *et al.* demonstrated an r-$GeO_2$ photodetector operating at 405 nm through oxygen-defect-induced absorption, with a responsivity of $6.92 \times 10^{-3}$ A/W and detectivity of $3.06 \times 10^9$ Jones.[38] These results also show that defects can extend detection beyond the band edge and that trapping can slow the response and reduce stability.[39–42] Phase control is another critical issue for $GeO_2$ photodetectors[43,44]. Quartz and other metastable $GeO_2$ phases have been used for solar-blind detection, but their environmental instability and water solubility limit the practical reliability of devices[45–47]. In contrast, the rutile phase is expected to provide improved robustness and more favorable electronic properties for long-term DUV operation. However, r-$GeO_2$ research is still in its early stages, and the relationship between its material properties and detector performance remains poorly understood.

In this work, we studied a metal-semiconductor-metal (MSM) photodetector based on MOCVD-grown r-$GeO_2$ (111) films under illumination at 233–267 nm. We measured dark-current dual sweeps with four bias histories, the bias-dependent photocurrent, responsivity, and PDCR, as well as the transient photoresponse at a fixed bias. The asymmetric dark-current I–V is attributed to contact asymmetry, and the shift of the current minimum from 0 V to bias-history-dependent charge trapping, which is strongly suppressed under illumination.

Undoped r-$GeO_2$ (111) films (~465 nm) were grown on single-crystal r-$TiO_2$ (111) substrates by MOCVD (Agilis, Agnitron Technology) using the seed-driven stepwise crystallization (SDSC) process.[48–50] The substrates were cleaned in piranha solution ($H_2SO_4$:$H_2O_2$ = 3:1), rinsed in acetone, isopropanol, and deionized water, and dried with $N_2$. Growth was performed at 925 °C and 80 Torr with tetraethylgermane (TEGe, $1.35 \times 10^{-5}$ mol/min) and $O_2$ ($8.94 \times 10^{-2}$ mol/min), Ar as the carrier and shroud gas, and 300 rpm susceptor rotation. After the same solvent cleaning, interdigitated Ni/Au (50/100 nm) Schottky electrodes were formed by photolithography, electron-beam evaporation, and lift-off, with a 250 µm × 300 µm active area ($7.5 \times 10^{-4}$ $cm^2$) and 20 µm finger spacing. The laser power was fixed at each wavelength by the third-harmonic output, from 1.85 mW (233 nm) to 49.9 mW (257 nm; Table S1). Because the beam (7 mm diameter, ~0.385 $cm^2$) overfilled the device, the irradiance (4.8–130 $mW/cm^2$) was multiplied by the active area to obtain the incident power (3.6–97 µW).

In the setup (Fig. 1), a tunable Ti:sapphire laser (Coherent Chameleon Vision Ultra; fundamental 700–800 nm) was frequency-tripled to provide 233–267 nm illumination. The beam passed through UV mirrors, an iris, and a variable attenuator, was split to monitor the power with a calibrated power meter, and uniformly illuminated the entire active region on the probe station. Under bias, the interdigitated electrodes collect photogenerated carriers laterally between adjacent fingers. Current–voltage characteristics were measured with a Keithley 4200A-SCS parameter analyzer in 1 V steps, with a 10 s hold at the starting voltage, a 5 s delay per step (≈0.2 V/s), and ‘Normal speed’. The laser was stabilized for 30 s before each time-dependent measurement.

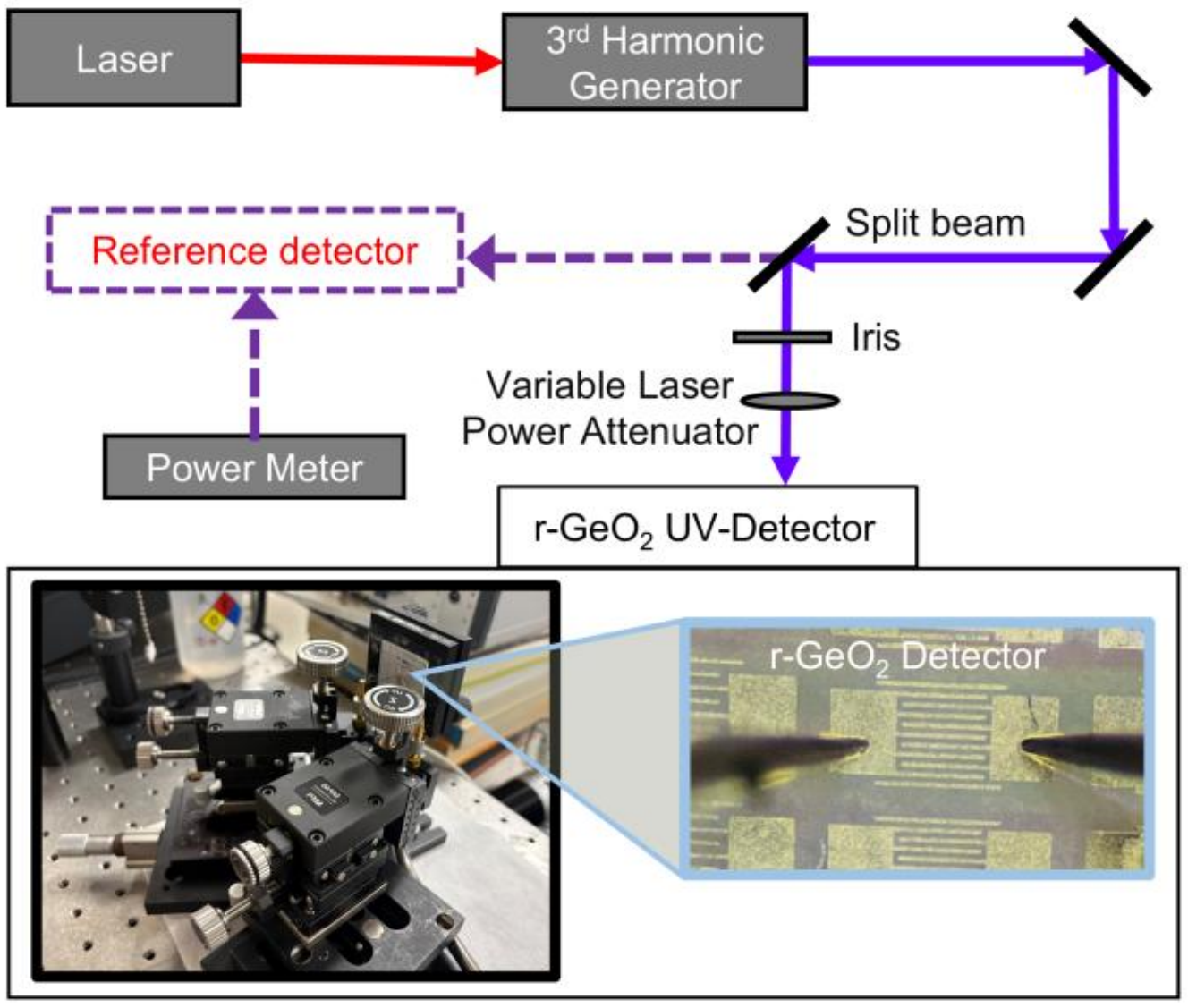

**FIG. 1.** Measurement setup, showing the third-harmonic UV beam path, power-calibration branch, probe station, and optical image of the r-$GeO_2$ MSM detector.

Figures 2(a)–2(d) show dark-current dual sweeps with four voltage histories: (a) starting at −10, …0 V and turning at +10 V, (b) starting at +10 V and turning at −10, …0 V, (c) starting at +10, …0 V and turning at −10 V, and (d) starting at −10 V and turning at +10, …0 V. The dark current remains in the $10^{-12}$ A range, reflecting the highly resistive undoped r-$GeO_2$ channel and the low leakage of the lateral MSM structure. Unlike an ideal MSM structure, the device shows two features with independent origins. First, the I–V branches are unequal when the bias polarity is reversed. This suggests a slight asymmetry between the two contacts, either in their energy levels (e.g., a slightly different Schottky-barrier height) or in their effective current-collection area, because the interdigitated geometry is not perfectly symmetric (e.g., unequal finger numbers and outermost fingers that collect from one side only). The energy-level difference may arise from local variations in the r-$GeO_2$ film, interface chemistry, and surface/interface states. Second, the current minimum shifts away from 0 V toward the polarity of the preceding bias, to ≈ −5 to −6 V after −10 V and ≈ +5 V after +10 V, and the shift becomes smaller as the preceding bias approaches 0 V. Because panels (a) and (c), and (b) and (d), are mirror images, the shift follows the bias history rather than a particular electrode, indicating charge trapping that persists during the sweep. Displacement currents could cause a similar shift at ~1 pA; capacitive charging decays within the 5 s step delay, but slower dielectric relaxation cannot be separated from trapping here. Cable or probe charging also cannot be strictly excluded, but the offset follows the bias history and is suppressed under illumination with the same wiring, pointing to a device origin. Figures 2(e) and 2(f) show the net photocurrent under 233–267 nm illumination on linear and logarithmic scales, defined as

$$\mathrm{I_{ph} = I_{light} - I_{dark}} \qquad (1)$$

where $\mathrm{I_{light}}$ and $\mathrm{I_{dark}}$ are the illuminated and dark currents.[51] Unlike the dark current, the photocurrent is nearly symmetric in bias polarity, with its minimum within ±1 V of 0 V (≈ ±5 V in the dark) [Fig. 2(f)]; the trapping-induced offset is thus strongly reduced but not removed, shifting in the forward sweep from −1 V at 233–237 nm to +1 V at 263–267 nm and remaining near +1 V in the reverse sweep. The photocurrent increases with bias in either direction owing to field-assisted carrier collection.[51,52] Because the incident power varies with wavelength (Table S1), the photocurrent is largest at ~240–250 nm and lowest at 233 nm, where the power was lowest. The detector contrast is quantified by the photo-to-dark current ratio (PDCR), defined as

$$\mathrm{PDCR = \frac{I_{light} - I_{dark}}{I_{dark}} = \frac{I_{ph}}{I_{dark}}} \qquad (2)$$

The PDCR at positive bias [Fig. 2(g)], calculated from the forward sweeps with the dark currents, reaches $\sim 10^3$, with a maximum near $4 \times 10^3$, owing to the ultralow dark current and field-enhanced photocurrent. PDCR rises rapidly at low bias as carrier extraction improves and varies weakly at higher bias, where the dark current and photocurrent both increase with field and carrier collection is already efficient.

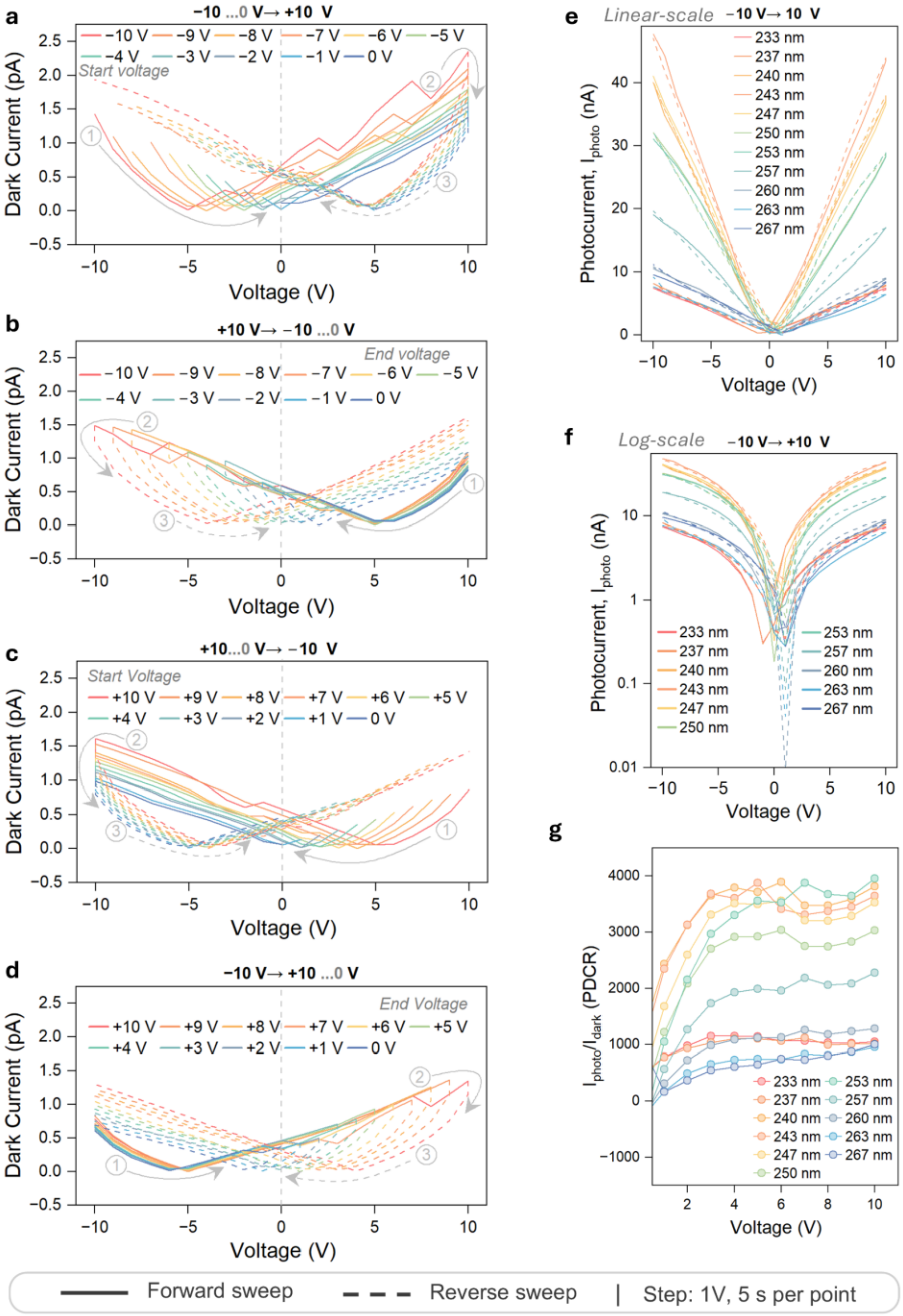

**FIG. 2.** Dark current and photoresponse (numbered arrows: sweep sequence). (a)–(d) Dark-current dual sweeps (start → turning voltage → start): (a) −10…0 V → +10 V, (b) +10 V → −10…0 V, (c) +10…0 V → −10 V, and (d) −10 V → +10…0 V. (e) Linear- and (f) logarithmic-scale photocurrent (−10 V → +10 V → −10 V) at 233–267 nm. (g) PDCR at positive bias.

Figure 3 shows the responsivity R, calculated from the net photocurrent and the optical power incident on the active MSM region,

$$R = \frac{\mathrm{I_{ph}}}{\mathrm{P_{active}}} = \frac{\mathrm{I_{light}} - \mathrm{I_{dark}}}{\mathrm{P_{active}}} \qquad (3)$$

where $P_{\mathrm{active}}$ is the optical power corrected for the active-device area.[51] The responsivity follows the bias dependence of the photocurrent [Figs. 3(a) and 3(b)], with R(+10 V)/R(−10 V) = 0.84–1.00, and its finite value at 0 V (up to 0.14 mA/W at 233 nm) [Figs. 3(c) and 3(d)] suggests a weak residual internal field under illumination. The highest measured responsivity is 2.1 mA/W at 233 nm and ±10 V. Because the incident power was lowest at this wavelength and trap-assisted gain can increase the responsivity at low intensity, this value may be partly enhanced. Responsivity decreases toward 267 nm with no peak near the band gap, and the spectra at positive and negative bias are nearly identical, with a local maximum at 240 nm at most biases [Figs. 3(c) and 3(d)]. Reported band gaps of r-$GeO_2$ range from 4.44 eV (calculated) to ~5.1 eV (thin films).[27–34,53,54] Calculations show that the band-edge transition at $\Gamma$ is dipole-forbidden, the transition from the second valence band is allowed only for $\mathrm{E} \perp \mathrm{c}$, and $\mathrm{E} \parallel \mathrm{c}$ absorption begins at 6.65 eV (186.5 nm).[53] Near-edge absorption is therefore weak and strengthens with photon energy, so the response rises toward 233 nm (5.32 eV). In our (111) film, the *c* axis is tilted by ~43° from the surface normal, so normally incident light has the $\mathrm{E} \perp \mathrm{c}$ component needed for this allowed transition. Dipans *et al.* observed a similar response, peaking at 220–230 nm, in PLD-grown (101)- and (002)-oriented r-$GeO_2$ MSM photodetectors and attributed it to the same weak band-edge transition, with the first allowed $\mathrm{E} \perp \mathrm{c}$ transition at ~5.04 eV (~246 nm),[55] consistent with our strong decrease beyond ~240 nm. The finite response at longer wavelengths reflects an absorption tail and defect-assisted transitions.[38,56]

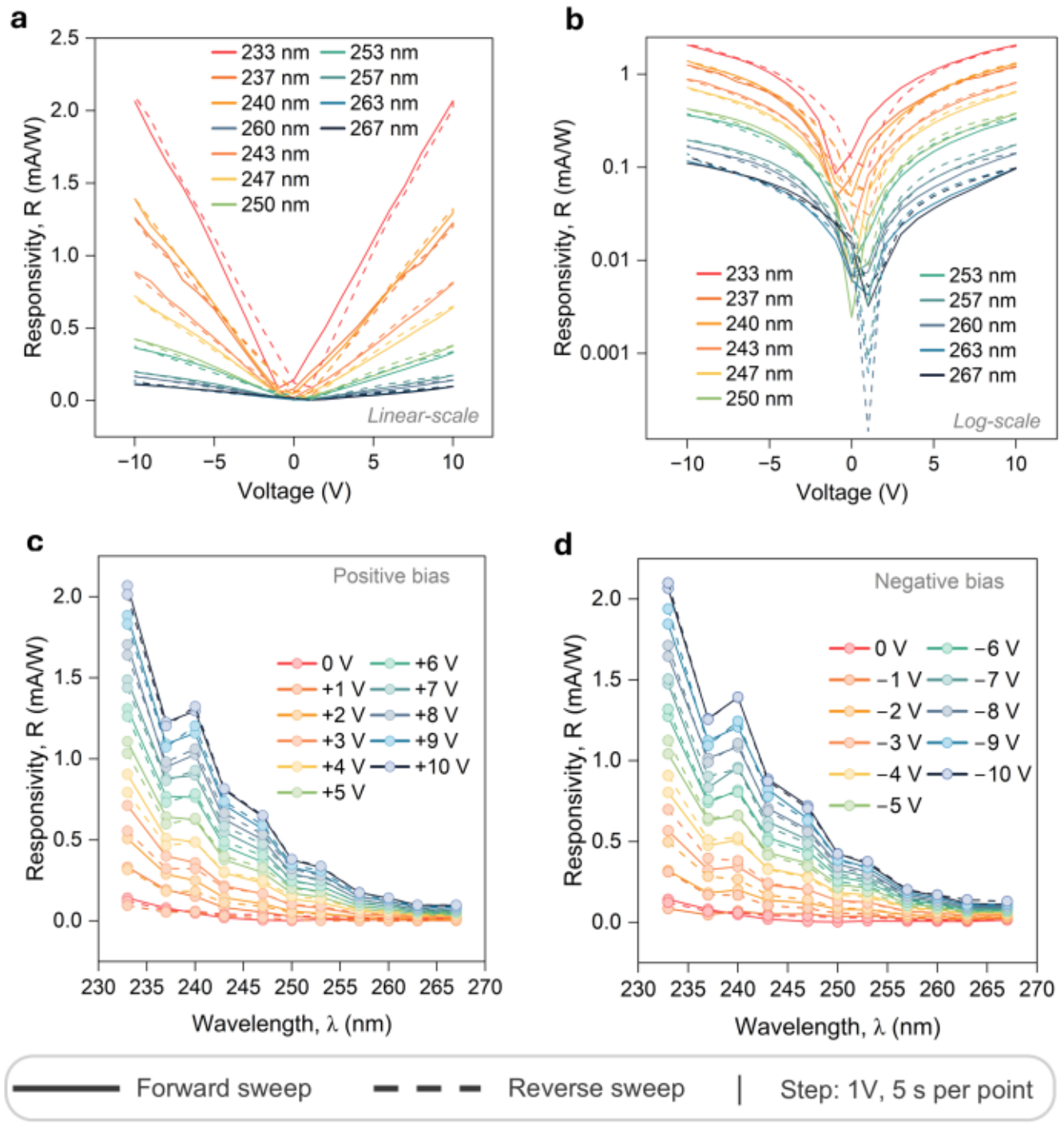

**FIG. 3.** Responsivity from the −10 V → +10 V → −10 V dual sweep. (a) Linear- and (b) logarithmic-scale responsivity versus bias at 233–267 nm. Spectral responsivity at (c) positive and (d) negative bias (0 to ±10 V).

The external quantum efficiency (EQE) is obtained as[51]

$$\mathrm{EQE} = \frac{\mathrm{hcR}}{\mathrm{q}\lambda} = \frac{1240\mathrm{R}}{\lambda} \qquad (4)$$

where $h$, $c$, $q$, and $\lambda$ are Planck's constant, the speed of light, the elementary charge, and the wavelength (in nm in the second form), and $R$ is the responsivity from Eq. (3). The maximum responsivity corresponds to an EQE of ~1.1%, indicating that only a fraction of the incident photons contributes to the collected charge because of weak absorption near the dipole-forbidden band edge, recombination, trapping, and nonideal extraction. Assuming that dark-current shot noise dominates, the specific detectivity is $D^* = R(A)^{1/2}/(2qI_{\mathrm{dark}})^{1/2} \approx 3.7 \times 10^{10}$ Jones at 233 nm and

+10 V ($A = 7.5×10^{-4}$ $cm^2$, $I_{dark}$ = 7.1 pA, the dark current). Table I compares these figures of merit with reported $GeO_2$ photodetectors.

**TABLE I.** Comparison with reported $GeO_2$-based photodetectors. For this work, D* is the shot-noise-limited estimate at +10 V, and $τ_r/τ_d$ (240 nm) is limited by the sampling interval.

| Photodetector | λ (nm) | $R$ (A/W) | PDCR | $D^*$ (Jones) | $τ_r/τ_d$ | Ref. |
|---|---|---|---|---|---|---|
| $GeO_2/SiO_2$ heterojunction (three-terminal) | 213 | $2.36×10^{-7}$ | 63.84 | $3.67×10^{5}$ | 0.11/0.15 s | [36] |
| $GeO_2/SiO_2/β-Ga_2O_3$ heterojunction (self-powered) | 213 | – | – | $3.11×10^{12}$ | 109/75 ms | [37] |
| r-$GeO_2$ (defect-induced absorption) | 405 | $6.92×10^{-3}$ | – | $3.06×10^{9}$ | – | [38] |
| r-$GeO_2$ (101) MSM on r-plane sapphire, 5 V | 225 | $5.8×10^{-3}$ | 50 | $4.4×10^{10}$ | 0.40/0.18 s | [55] |
| r-$GeO_2$ (101) MSM on a-plane sapphire, 5 V | 230 | $1.8×10^{-3}$ | 95 | $7.4×10^{10}$ | 0.51/0.14 s | [55] |
| r-$GeO_2$ (002) MSM on m-plane sapphire, 5 V | 220 | 1.60 | 413 | $4.6×10^{12}$ | 14.70/3.55 s | [55] |
| **r-$GeO_2$ (111) MSM, 10 V** | **233** | **$2.1×10^{-3}$** | **~$4×10^{3}$** | **~$3.7×10^{10}$** | **0.45/0.30 s** | **This work** |

Figure 4 shows the time-dependent photoresponse at a fixed bias of +10 V for 240, 250, 260, and 267 nm, normalized by the steady-state illuminated current to compare the dynamics independently of the photocurrent magnitude. Transient measurements were not performed at 233 nm; 240 nm (5.17 eV) is therefore the shortest wavelength examined, whereas 267 nm (4.64 eV) is closest to the band edge. The photocurrent reproducibly follows repeated light-on/off cycles at all four wavelengths. Upon light-on, the current rises rapidly, reflecting prompt photogeneration and field-assisted lateral collection; at 10 V across the 20 $μ$m spacing, the average lateral field is ~$5×10^3$ V/cm. The rise is much faster than the decay: after light-off, the current first drops by more than an order of −10…0 V and then decays slowly, forming a long tail. At 240 nm, $τ_r$ = 0.45 s and the fast decay time $τ_{d1}$ = 0.30 s, both close to the sampling interval and therefore upper limits; the slow decay ($τ_{d2}$) does not reach a steady state within the 30 s dark period. This slow recovery indicates that a fraction of photogenerated carriers remains trapped and is gradually released, which may reflect weak photomemory or persistent photoconductivity, as commonly associated with defect- or interface-related trapping in oxide UV photodetectors.[56–59] The recovery is also wavelength-dependent. At 240 nm, the photon energy (5.17 eV) lies above the ~5.0–5.1 eV onset of strong allowed absorption, favoring band-to-band photogeneration, whereas at 260 and 267 nm, near the dipole-forbidden band edge where intrinsic absorption is weak,[53] defect-assisted or band-tail absorption may contribute relatively more, increasing the involvement of trapped carriers and slowing the recovery.[38,56–58]

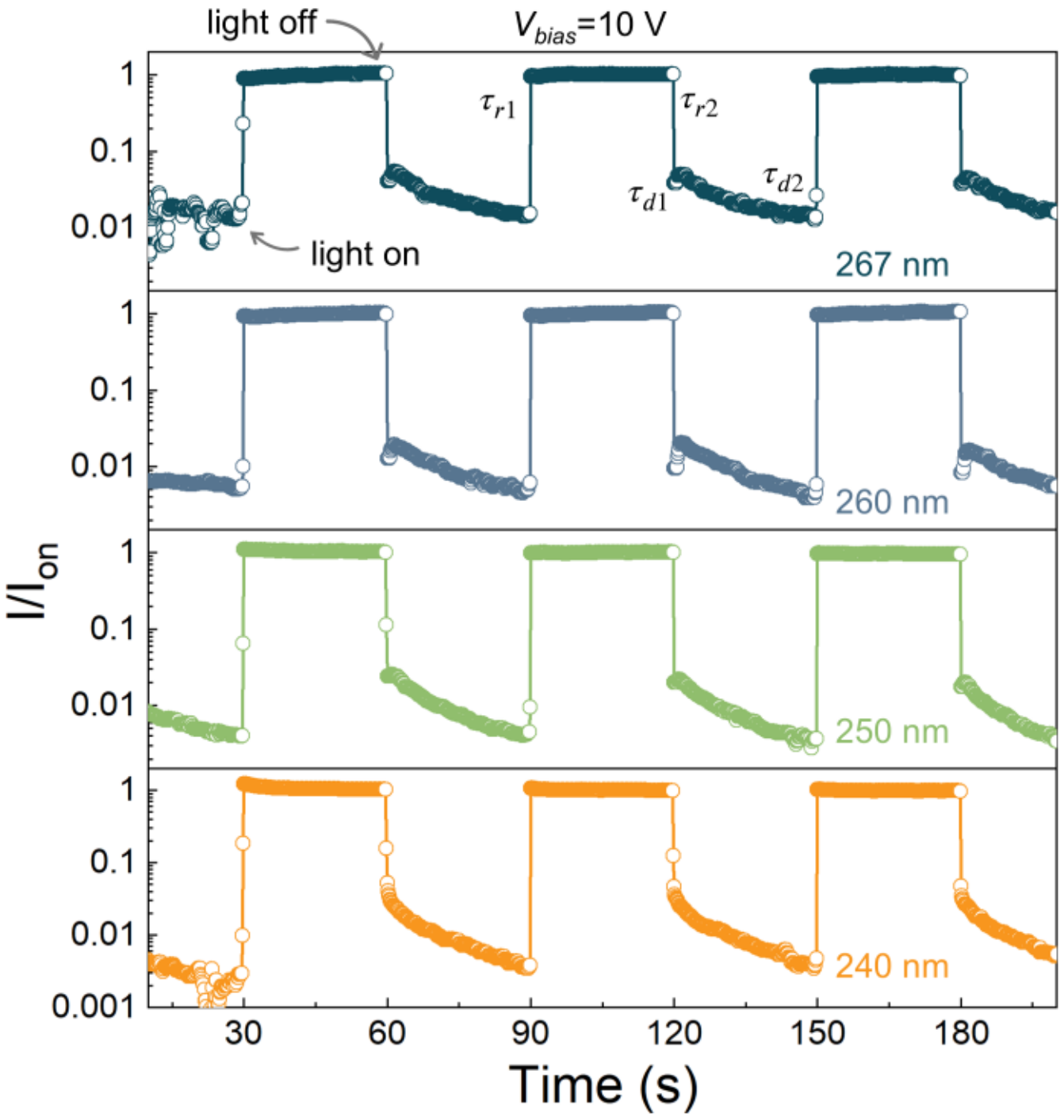

**FIG. 4.** Normalized current $I/I_{on}$ (logarithmic scale) under periodic UV illumination at a fixed bias of +10 V for 240, 250, 260, and 267 nm.

Figure 5 illustrates the proposed mechanism, with electrode A biased and electrode B grounded. Figure 5(a) shows the band diagram without trapped charge. For simplicity, the hypothesized contact asymmetry is drawn as a higher barrier at A. This gives unequal I–V branches, but the minimum stays at 0 V.

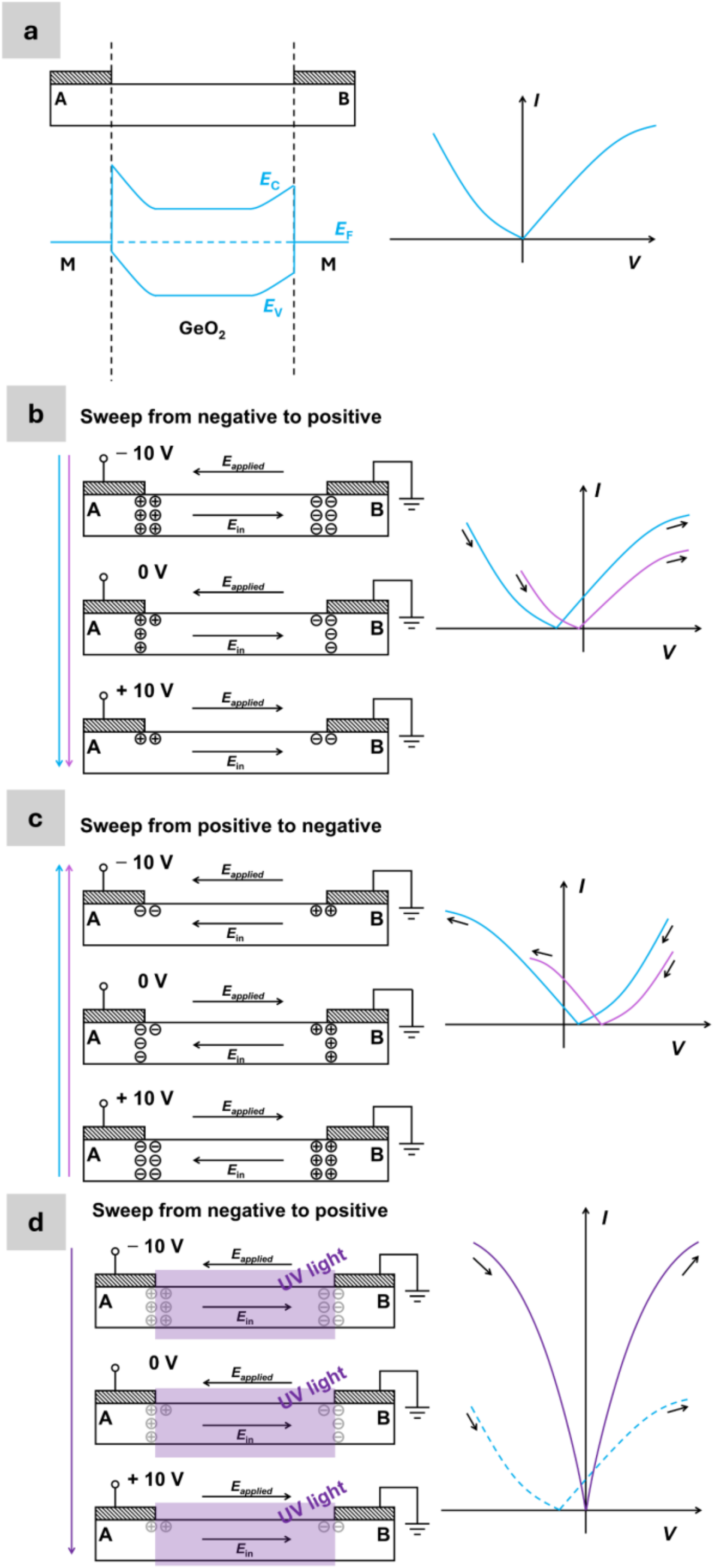

**FIG. 5.** Proposed mechanism (A biased, B grounded). (a) Band diagram with the hypothesized contact asymmetry (higher barrier at A); the I–V branches are unequal, with the minimum at 0 V. (b) Negative-to-positive dark sweep: trapped charge creates $E_{in}$ opposing $E_{applied}$, shifting the minimum to negative bias. (c) Positive-to-negative dark sweep: reversed charge shifts the minimum to positive bias. Magenta: smaller preceding voltage than blue. (d) Sweep (b) under UV: the photocurrent (solid) far exceeds the dark current (dashed), so the minimum approaches 0 V.

Figures 5(b) and 5(c) explain the shift of the current minimum in Figs. 2(a)–2(d) by bias-induced charge trapping. Because lateral transport occurs mainly through the top-surface and near-surface region, carriers can be captured by surface/contact and near-surface defect states under bias. For a negative-to-positive sweep [Fig. 5(b)], the initial −10 V produces an applied field $E_{\text{applied}}$ from B toward A, so positive charge accumulates near A and negative charge near B, creating an internal field $E_{\text{in}}$ from A toward B, opposite to $E_{\text{applied}}$. Because the trapped charge is released slowly, part of it persists, decreasing gradually, as the bias is swept through 0 V toward +10 V, and the minimum occurs at the negative bias at which $E_{\text{applied}}$ cancels $E_{\text{in}}$. A smaller negative starting voltage stores less charge and gives a smaller shift, consistent with Fig. 2(a). For a positive-to-negative sweep [Fig. 5(c)], the initial +10 V reverses the trapped-charge polarity and $E_{\text{in}}$, shifting the minimum to positive bias, consistent with Fig. 2(c). The offset thus follows the polarity of the preceding bias, producing sweep-direction-dependent hysteresis. Sweeps that start from the same fixed bias store similar trapped charge, explaining the nearly constant minimum in the first half of Figs. 2(b) (≈ +5 V) and 2(d) (≈ −5 to −6 V), whereas the second half depends on how far the bias was swept. This behavior can be described phenomenologically by an effective channel voltage,

$$V_{eff} = V_{\text{app}} + V_{\text{trap}} \quad (5)$$

where $V_{\text{app}}$ is the applied voltage and $V_{\text{trap}}$ is the history-dependent contribution of the trapped charge, positive after a negative preceding bias and negative after a positive one. At the current minimum, the net lateral field is compensated ($V_{\text{eff}} \approx 0$), so the applied voltage at the minimum is

$$\mathrm{V}_{\text{app,min}} \approx -\mathrm{V}_{\text{trap}} \quad (6)$$

Figure 5(d) shows the same sweep under UV illumination. The trapped charge is still present, but the photogenerated carrier density is much larger, as reflected by a photocurrent of about three orders of magnitude above the dark current [Fig. 2(g)]. The trapped charge is therefore effectively screened, and the current is governed mainly by the applied field, bringing the photocurrent minimum close to 0 V. Screening alone cannot explain the wavelength-dependent residual offset [Figs. 2(e) and 2(f)]; illumination likely changes the trap occupancy, with near-band-edge excitation involving more defect-assisted absorption. Trapped charge near a metal/r-$GeO_2$ contact may also alter the Schottky barrier and thus carrier injection, as reported for oxide photodetectors.[42,56–58,60] Its slow release after illumination also accounts for the long decay tail in Fig. 4. Residual trapped charge thus provides a common basis for the shifted current minimum, hysteresis, photomemory, and possible weak persistent photoconductivity.[42,52,56–58,60]

In summary, we demonstrated an MSM deep-UV photodetector based on undoped MOCVD-grown r-$GeO_2$ (111) on r-$TiO_2$ (111), with ultralow dark current (~$10^{-12}$ A) and photoresponse from 233 to 267 nm. The responsivity reaches 2.1 mA/W at 233 nm and +10 V, corresponding to an EQE of ~1.1% and a specific detectivity of ~$3.7 \times 10^{10}$ Jones, and rises toward shorter wavelengths without a band-gap peak, as expected from the dipole-forbidden band-edge transition. The dark-current minimum shifts toward the polarity of the preceding bias, indicating charge trapping that is strongly suppressed under illumination. Transients at +10 V show a reproducible on/off photoresponse with a slow decay tail from delayed carrier release from traps. Further improvements in film quality are needed to enhance carrier transport and photoresponse.

## Supplementary Materials

**Table S1.** Laser power, irradiance, and optical power incident on the active region at each wavelength. The irradiance is the laser power divided by the beam area (7 mm diameter, 0.385 $cm^2$), and the active-region power is the irradiance multiplied by the active area ($7.5 \times 10^{-4}$ $cm^2$).

| Wavelength (nm) | Laser power (mW) | Irradiance ($mW/cm^2$) | Power on active region (µW) |
| --- | --- | --- | --- |
| 233 | 1.85 | 4.8 | 3.6 |
| 237 | 3.35 | 8.7 | 6.5 |
| 240 | 14.77 | 38.4 | 28.8 |
| 243 | 27.66 | 71.9 | 53.9 |
| 247 | 29.25 | 76.0 | 57.0 |
| 250 | 38.75 | 100.7 | 75.5 |
| 253 | 43.95 | 114.2 | 85.7 |
| 257 | 49.91 | 129.7 | 97.3 |
| 260 | 32.76 | 85.1 | 63.8 |
| 263 | 33.86 | 88.0 | 66.0 |
| 267 | 44.35 | 115.2 | 86.4 |

**Alt text:**

Table listing the laser power, irradiance, and optical power on the active region for 11 excitation wavelengths from 233 to 267 nm. The laser power ranges from 1.85 mW at 233 nm to 49.91 mW at 257 nm, corresponding to irradiances of 4.8–129.7 $mW/cm^2$ and active-region powers of 3.6–97.3 µW. The lowest power occurs at the shortest wavelength, 233 nm.

## Acknowledgments

The authors acknowledge the support from the High Tech West (HTW) award at the University of Utah, the Pilot Funding through the HCI/Engineering Innovation in Cancer Engineering (ICE) Partnership Seed Grants, the University of Utah start-up fund, and PIVOT Energy Accelerator Grant U-7352FuEnergyAccelerator2023. The authors also acknowledge partial support from the U.S. National Science Foundation under award No. CMMI-2420706.

## Author Declarations:

### Conflict of Interest

The authors have no conflicts to disclose.

### Author Contributions

**Imteaz Rahaman:** Writing-original draft (Lead); Formal analysis (Lead); Investigation (Equal); Methodology (Equal); Data Curation (Equal). **Botong Li**: Methodology (Equal), Formal analysis (Supporting); Writing – review & editing (Supporting). **Seyedeh Shadi Mirmohammadi**: Data Curation (Equal); Formal analysis (Equal); Investigation (Equal); Writing – review & editing (Supporting). **Afrouz Taherian**: Formal analysis (Equal); Investigation (Equal); Data Curation (Equal); Writing – review & editing (Supporting). **Berardi Sensale Rodriguez**: Resources (Equal). **Michael A. Scarpulla**: Resources (Equal), Writing – review & editing (Equal). **Steve Blair**: Resources (Equal), Supervision (Equal), Project administration (Equal), Writing – review & editing (Equal). **Kai Fu**: Supervision (Equal), Project administration (Equal), Resources (Equal), Conceptualization (Equal), Writing – review & editing (Equal).

## Data Availability

The data that support the findings of this study are available from the corresponding author upon reasonable request.